# Inverse Student Simulation for Validating Structured Student-State Representations

**Xianghui MENG, Jionghao LIN[*]**
*The University of Hong Kong, Hong Kong SAR, China*
*jionghao@hku.hk

**Abstract:** Intelligent tutoring systems may make personalized decisions based on student-state labels that appear accurate but are not actually grounded in an individual student’s behavior. Existing evaluations often test whether these labels can be predicted accurately, but not whether they genuinely reflect student-specific evidence. We present inverse student simulation (ISS) that examines whether structured student-state labels vary meaningfully across students, can be recovered from dialogue evidence, and are actually used in downstream student simulation. ISS represents the student state using 30 knowledge-component (KC) mastery probabilities, 70 misconception-code probabilities, and four exploratory metacognition-labeled fields. We evaluate ISS on 394 MathDial dialogues involving human tutors and an LLM-simulated student role. Two coders independently assigned broad human categories, achieving substantial agreement ($\kappa$=0.701–0.847). KC estimates contained limited but detectable student-specific information: the inverter achieved a mean within-dialogue Spearman correlation of 0.274 and 40.7% top-3 overlap, although a simple label-free heuristic achieved lower Brier error than the full-dialogue inverter (0.028 vs. 0.038). Misconception evaluation exposed a stronger failure: the same four misconception codes appeared in every dialogue, meaning that the labels did not meaningfully distinguish individual students’ misconceptions. The metacognition-labeled fields were determined by dialogue length and dialogue identifiers rather than observed student behavior, so they could not be interpreted as valid indicators of metacognition. Forward simulation further showed that replacing the structured student state with random values had almost no effect on predicted student responses, suggesting that the simulator relied mainly on the dialogue context rather than the structured state. ISS provides a systematic way to identify such problems before student-state labels are used for personalized feedback, problem selection, or teacher-facing decisions.

## 1. Introduction

Large language model (LLM)-based tutoring systems increasingly engage students in multi-turn conversations to explain concepts, elicit reasoning, diagnose errors, and provide feedback (Macina et al., 2023; Scarlatos et al., 2025). These conversations contain information beyond whether a student gives a correct or incorrect answer. For example, a student may demonstrate partial understanding of a skill, follow an incorrect solution strategy, reveal a misconception, request help, or express uncertainty. Tutoring systems can convert such information into structured student-state representations and use them to personalize subsequent instruction, such as selecting the next problem, generating feedback, or presenting information on teacher dashboards (Corbett et al., 1997; VanLehn, 2011). In this study, we examine three types of structured student state: (1) knowledge-component (KC) mastery, which represents estimated proficiency in specific skills (Corbett & Anderson, 1994; Piech et al., 2015); (2) misconception labels, which represent possible patterns underlying students' errors (Mitton et al., 2026; Wang et al., 2024); and (3) exploratory metacognition-labeled fields, intended to characterize behaviors such as monitoring, help seeking, confidence calibration, and responses to hints (Azevedo et al., 2009; Toomla et al., 2025; Winne & Perry, 2000; Zimmerman, 2000).

However, a structured student-state label that appears reasonable is not necessarily a valid representation of the individual student. A label may instead reflect common label patterns, characteristics of the problem, annotation or post-processing rules, or information from surrounding tutor turns rather than evidence from the student’s own behavior. If such labels are subsequently used for personalized feedback or problem selection, the system may appear to personalize instruction without actually representing meaningful differences among students. Existing model evaluation typically focuses on whether a model can accurately reproduce a set of target labels and often assumes that those labels themselves are valid. Consequently, existing evaluation provides limited evidence about whether structured student-state labels are genuinely grounded in student-specific dialogue evidence rather than simpler sources of information. This validation gap is important because unsupported student-state inferences may influence subsequent educational decisions.

To address this problem, we introduce **Inverse Student Simulation (ISS)**, a model-agnostic evaluation framework for examining whether structured student-state representations are sufficiently grounded before they are used for educational decisions. Rather than evaluating prediction accuracy alone, ISS examines three aspects of a structured student state. First, it tests whether the target labels meaningfully vary across students rather than being dominated by repeated labels or construction rules. Second, it examines whether the structured state can be recovered from student-dialogue evidence beyond simple label priors and other shortcuts. Third, it tests whether a downstream student simulator actually uses the structured state when predicting subsequent student responses. The third aspect is important because an LLM given the full conversation may generate a plausible next response primarily from recent dialogue turns while making little use of the supplied student-state representation. We evaluate ISS using MathDial dataset, which contains multi-turn mathematics dialogues between human tutors and an LLM-simulated student role (Macina et al., 2023). Accordingly, this study evaluates the validity and use of structured student states within a labeling and simulation pipeline rather than claiming to recover latent psychological states from real students. Three **R**esearch **Q**uestions (**RQ**s) guide the study:

**RQ1**. To what extent do structured student-state labels reflect student-dialogue evidence rather than problem cues, label priors, or label-construction rules?

**RQ2**. How reliably can knowledge-component mastery, misconception labels, and metacognition-labeled fields be recovered as individualized student-state representations?

**RQ3**. To what extent does a downstream student simulator use the structured student state when predicting subsequent student responses under full dialogue context?

This study makes three contributions. *First*, we identify an important limitation of conventional student-model evaluation: accurately reproducing a structured label does not establish that the label is individualized or grounded in student behavior. We therefore provide a systematic approach for evaluating the grounding and validity of structured student-state representations before they inform educational decisions. *Second*, ISS provides a reusable, model-agnostic evaluation framework that combines label-distribution checks, comparisons with simple label-prior baselines, recovery from dialogue evidence, state perturbation, and forward simulation. Together, these analyses examine both whether structured student-state information is supported by student dialogue and whether downstream models actually use it. *Third*, applying ISS to MathDial dataset reveals distinct patterns across the three examined student-state facets. KC estimates retain limited but detectable student-specific structure, whereas misconception labels largely collapse to a repeated label pattern and the metacognition-labeled fields are determined by construction rules rather than observed student behavior. Forward simulation shows that the structured student state has little practical influence on predicted responses when the full dialogue context is available. These findings demonstrate the need to validate each student-state component before using it to support personalized feedback, problem selection, or teacher-facing decisions

# 2. Related Work

## *2.1 Knowledge Tracing and Student Modeling*

Knowledge tracing estimates how a student’s knowledge develops as the student interacts with learning activities. Bayesian Knowledge Tracing (BKT), for example, uses students’ practice opportunities and responses to estimate mastery of a target skill (Corbett & Anderson, 1994). Neural-based approaches extend this modeling to longer interaction histories and more complex response patterns (Piech et al., 2015; Zhang et al., 2017; Ghosh et al., 2020). More recent work has begun to use tutoring dialogue as an additional source of evidence about student understanding (Berthon & van der Schaar, 2025; Scarlatos et al., 2025). However, dialogue-based student modeling introduces an additional challenge because a student response may reflect not only the student’s knowledge, but also clues from the tutor, the current problem, or preceding conversational turns. Consequently, a model may produce a plausible student-state estimate without relying primarily on evidence about the individual student. Prediction accuracy alone therefore does not establish that a structured student-state representation is grounded in student-specific dialogue evidence. ISS addresses this limitation by examining both whether structured states can be recovered from the dialogue and whether they are subsequently used by a student simulator.

## *2.2 Misconception Diagnosis in Tutoring*

Misconception diagnosis aims to identify the incorrect rules, beliefs, or reasoning patterns underlying a student’s response. Recent studies have used student responses and tutoring dialogues to identify error types, support remediation decisions, and explain mathematical mistakes (Mitton et al., 2026; Wang et al., 2024). Such representations can support more targeted feedback because different errors may require different instructional responses. However, strong prediction performance does not necessarily mean that a model distinguishes among individual students’ misconceptions. If a small number of misconception labels occur very frequently, a model can obtain high F1 or ranking performance by repeatedly predicting these common labels. Evaluation should therefore consider not only prediction scores, but also whether misconception labels meaningfully vary across students and whether simple label-frequency baselines can achieve similar performance. ISS incorporates these checks to distinguish student-specific misconception information from performance that can be explained by label prevalence.

## *2.3 Large Language Model Student Simulation and Tutoring Dialogue*

Large language models can generate fluent tutor and student utterances, making them increasingly useful for tutoring-dialogue research and student simulation (Macina et al., 2023; Scarlatos et al., 2025). Datasets such as MathDial and CIMA provide multi-turn tutoring interactions in which student roles explain their reasoning, receive feedback, and revise their answers (Macina et al., 2023; Stasaski et al., 2020). These dialogues create opportunities to model richer aspects of student state than correctness alone. At the same time, the fluency of an LLM-generated response does not establish that the response is controlled by the intended student-state representation. When the model has access to the full dialogue history, recent conversational turns may already provide enough information to generate a plausible next response. The simulator may therefore appear consistent with a structured student state while making little practical use of that state. This creates a need to evaluate not only whether a student-state representation can be generated, but also whether it actually influences subsequent simulated student behavior.

## *2.4 Testing Whether Structured Student States Influence Simulation*

One way to evaluate the functional role of a structured student state is to change the supplied state and observe whether the simulator’s predictions change. In ISS, a forward simulator predicts the next student response using both the dialogue information and a structured student-state record. If predictions are consistently better when the intended state is provided than when the state is replaced with random or alternative values, this provides evidence that the simulator is using information from the structured state. This comparison becomes more difficult when the full dialogue context is available because the simulator can rely on recent conversational information instead of the structured state. We refer to this behavior as a contextual shortcut, in which the model predicts the next response from nearby dialogue cues while largely ignoring the intended student-state representation. ISS therefore compares state perturbations under full dialogue context and uses reduced-context conditions, including state-only and context-dropout analyses, to examine whether the structured state becomes more influential when conversational cues are limited.

## 3. Method

As shown in Figure 1, Inverse Student Simulation (ISS) begins with tutoring-dialogue evidence, estimates a structured student-state record $\boldsymbol{Z}$, and then evaluates whether the resulting state components are sufficiently grounded for educational use. ISS first examines whether the structured labels meaningfully vary across dialogues and whether they can be recovered from student-dialogue evidence beyond simple baselines or repeated label patterns. It then uses forward replay to test whether the structured state actually influences predictions of subsequent student responses. Unlike conventional predictive evaluation, which typically assumes that the target labels themselves are valid, ISS also examines how the labels were constructed and whether apparently strong performance can be explained by label prevalence, construction rules, or surrounding dialogue context. These checks provide evidence about whether a student-state component is sufficiently supported before it is used for teacher dashboards, problem selection, or feedback generation.

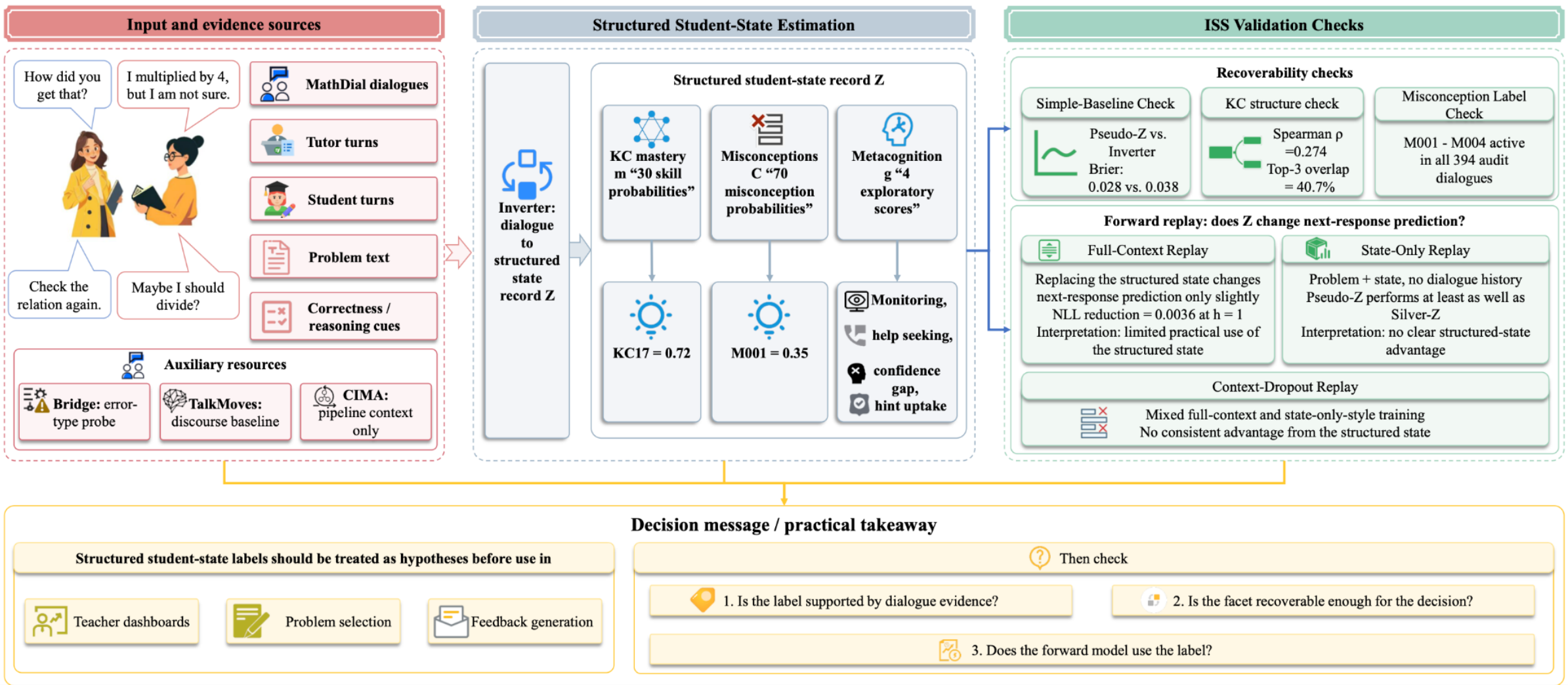

*Figure 1.* ISS workflow for validating structured student-state labels in tutoring dialogue. ISS estimates a structured state record from dialogue evidence, checks target non-degeneracy and recoverability, and perturbs the record in forward replay to test whether predictions are sensitive to the state before it is considered for problem selection, or feedback generation.

### *3.1 Datasets and evaluation scope*

**MathDial** is the primary dataset used in this study and contains multi-turn mathematics tutoring dialogues between human tutors and a simulated student role with specified mathematical errors (Macina et al., 2023). The processed test split contains 599 dialogues, of which 394 have both silver student-state labels and broad categories independently coded by two authors and therefore form the main evaluation set. Because 275 of these dialogues overlap the inverter training fold and 38 overlap the development fold, the remaining 81 non-overlapping dialogues are reported separately as a held-out sensitivity analysis rather than treating all 394 dialogues as fully held out. The internal MathDial manifest contains 1,429 dialogues split into 1,000 training, 142 development, and 287 test dialogues, and the archived inverter training artifact contains 2,015 supervised fine-tuning examples generated from the 1,000 training dialogues through prefix sampling. The full 599-dialogue processed test split is additionally used for BKT and full-context forward replay, where silver labels are not required. For human validation, the two authors independently coded KC level, primary misconception, metacognitive event, and confidence without viewing silver labels or model outputs; Coder A serves as the primary reference, and Coder B assesses inter-coder agreement. **Bridge** (Wang et al., 2024), **TalkMoves** (Suresh et al., 2022), and **CIMA** (Stasaski et al., 2020) support only auxiliary misconception, discourse, embedding, and cross-corpus diagnostics and do not ground the primary ISS results. All datasets are publicly available.

### *3.2 Structured state record and label conditions*

For each tutoring dialogue, the pipeline constructs a structured student-state record $\boldsymbol{Z}$ containing 30 knowledge-component (KC) mastery probabilities, 70 misconception-code probabilities, and four exploratory metacognition-labeled fields for monitoring, help seeking, confidence-correctness gap, and hint uptake. Two label states are relevant to the reported analyses: the implementation labels them V2 and V3, but because no V1 state is used here, we refer to them as **Initial-Z** and **Silver-Z**. Initial-Z is generated from the mathematics problem and dialogue transcript using `gpt-4o-mini` with temperature 0, JSON response mode, up to five retries, deterministic JSON repair, and schema validation; the exact API snapshot was not retained. Silver-Z is produced by deterministic post-processing and serves as the primary silver supervision rather than human-validated ground truth. For KC mastery, Initial-Z and rule-based pseudo-state probabilities are combined with weights 0.6 and 0.4 and mapped to predefined low, medium, and high levels. For misconceptions, the four highest-scoring pseudo-state codes are raised to at least 0.35 when their pseudo-state probabilities are at least 0.02, and probabilities of at least 0.30 are treated as active. The four codes central to our results represent adding numerators and denominators separately (M001), ignoring denominator reconciliation in fraction addition (M002), incorrectly inverting during multiplication (M003), and failing to invert the divisor during fraction division (M004). These thresholds and catalogue labels are operational construction choices rather than validated educational diagnoses. For the four metacognition-labeled fields, Silver-Z replaces Initial-Z values with deterministic functions of student-turn count and normalized dialogue-identifier hashing, followed by clipping, so we treat them as construction variables rather than behavior-derived measures. Forward replay compares **Silver-Z**, the post-processed state, with **Pseudo-Z**, a dialogue-prefix rule-based control, and **Random-Z**, independently sampled state values, to test whether next-response prediction depends specifically on the supplied structured state.

### *3.3 Inverter and forward replay models*

The inverter tests whether the structured student-state record can be recovered from the dialogue evidence it is intended to summarize. Unlike conventional student simulation, which maps state to behavior, ISS reverses this direction: given the mathematics problem and a dialogue prefix, the inverter predicts $\boldsymbol{Z}$, including all 30 KC probabilities, 70 misconception probabilities, and four metacognition-labeled fields. Recoverability beyond simple priors or construction rules is treated as evidence that a state facet contains dialogue-specific information, not as evidence that the student's true latent state has been identified. We fine-tune `Qwen/Qwen2.5-3B-Instruct` with QLoRA using 4-bit NF4 quantization, bfloat16 computation, rank 32, scaling 64, dropout 0.05, and adaptation of the query, key, value, and output projection modules. Training uses five epochs, batch size 4, gradient accumulation 4, learning rate 2×10−4, cosine scheduling, warmup ratio 0.03, weight decay 0.01, maximum input/output lengths of 1,024/512, early stopping with patience 3, and seeds 42, 1, and 2. The training set contains 2,015 examples from 1,000 unique dialogues; evaluation uses temperature 0 with the same deterministic JSON repair and schema validation as label generation. The archived configuration records the model identifier but not a revision hash. Forward replay uses the same backbone with QLoRA rank 16, scaling 32, and dropout 0.05. The full-context simulator is trained on 11,937 problem-dialogue-state examples, the state-only simulator on 11,937 problem-state examples, and the context-dropout simulator on 11,722 examples comprising 6,978 full-context and 4,744 state-only-style examples; all predict only the next student-role utterance. Replay is evaluated at horizons of 1, 3, and 5 student-role turns, with full context testing whether $\boldsymbol{Z}$ contributes beyond the preceding dialogue and the state-only and context-dropout conditions providing complementary reduced-context diagnostics.

### *3.4 Evaluation metrics and diagnostic controls*

Evaluation is conducted separately for the three student-state facets because KC mastery, misconception labels, and metacognition-labeled fields have different structures and should not be interpreted using a single performance measure. We also compare the main models with simple controls to determine whether strong performance reflects student-specific dialogue information or can be explained by label prevalence or construction rules.

For **KC mastery**, we examine both overall prediction quality and whether the inverter preserves meaningful differences among KCs within individual dialogues. Brier score measures the mean squared difference between predicted and Silver-Z KC probabilities, with lower values indicating closer agreement. Expected calibration error (ECE) compares predicted probabilities with binary Silver-Z targets obtained using a threshold of 0.50 across 15 equal-width probability bins. Per-KC AUC evaluates how well the inverter distinguishes higher and lower target values for each KC across dialogues and is macro-averaged across KCs for which the metric can be calculated. We report pooled AUC separately because pooling all KCs can also reflect differences in how frequently particular KCs occur rather than individualized discrimination. To examine the within-dialogue structure of KC estimates, Spearman correlation compares the ordering of all 30 predicted KC probabilities with the ordering of the corresponding Silver-Z targets. Top-3 overlap measures how many of the three highest-ranked predicted KCs also appear among the three highest-ranked target KCs. For two randomly selected sets of three from 30 KCs, the expected overlap is 10%, providing a simple reference point. We additionally calculate Bernoulli entropy at dialogue-prefix lengths of 2, 4, 8, and the full dialogue to examine whether KC estimates become more certain as additional dialogue evidence becomes available.

For **misconception labels**, F1@1, F1@5, and mean reciprocal rank (MRR) are interpreted together with active-label prevalence, entropy, across-dialogue variance, and performance of a zero-parameter label-prior baseline. These additional checks are important because high ranking performance can be misleading when the same misconception codes are active across many dialogues. We therefore compare the Initial-Z labels with the post-processed Silver-Z labels to determine how much structure is introduced during label construction. Additional diagnostic analyses progressively examine whether misconception-related information is present in the dialogue and whether it aligns with the silver label space. These include a zero-shot language-model probe, a TF-IDF classifier, alignment between the 70 misconception codes and six broader human categories, and comparison of silver labels with Coder A's six-category judgments. A further sensitivity analysis examines performance across human-coded and planted error patterns.

For the four **metacognition-labeled fields**, Pearson correlation measures how well the inverter reproduces the deterministic V3 targets. Because these targets were generated through construction rules rather than directly from observed metacognitive behavior, these correlations are interpreted only as **reproduction of the label-construction procedure**, not as evidence that the model has recovered student metacognition.

For **forward replay**, negative log-likelihood (NLL) is calculated only over target student-role tokens, and perplexity is defined as the exponential of NLL. The primary analysis uses **9,987 full-context examples from 394 dialogues**. NLL is first averaged within each dialogue, after which structured-state conditions are compared using paired Wilcoxon tests, Holm correction for multiple comparisons, effect-size estimates, and confidence intervals clustered at the dialogue level. The smaller state-only and context-dropout conditions provide complementary checks of whether structured-state information becomes more useful when dialogue context is reduced.

## 4. Experiments and results

The inverter and replay models are trained and evaluated against automatically generated silver labels. Their performance therefore indicates how well the current structured-state representation can be recovered and used by downstream models, rather than directly measuring student knowledge, misconceptions, or metacognition. For complementary human validation, two authors independently coded the 394-dialogue evaluation set using broader KC, misconception, confidence, and metacognitive-event categories. Coder A serves as the primary human reference in the progressive diagnostic analyses, while Coder B is used to assess inter-coder agreement. Code and reproducibility materials for the analyses are available at https://github.com/GEMLabHKU/inverse-student-simulation.

### *4.1 RQ1: Label priors and dialogue evidence*

RQ1 examines whether the structured student-state labels contain information specific to the student dialogue or can instead be explained by simpler sources such as label priors and construction rules. For KC mastery, the rule-based Pseudo-Z baseline achieves a Brier score of 0.028 on the 394-dialogue evaluation set, compared with 0.038 for the full-dialogue inverter. Providing additional dialogue context also produces little improvement: inverter Brier decreases only from 0.040 with a two-turn prefix to 0.038 with the full dialogue. Its per-KC macro AUC is 0.506, indicating little ability to distinguish higher and lower KC targets across dialogues for the same KC. As a separate conventional reference, BKT achieves a Brier score of 0.071 on the full 599-dialogue processed test split. Taken together, these results suggest that the current KC labels contain some predictable structure, but much of it can be reproduced without using the full student dialogue.

The limitation is stronger for misconception labels. After deterministic post-processing into Silver-Z, the same four fraction-operation misconceptions are active in all 394 evaluation dialogues: adding numerators and denominators separately (M001), ignoring the need to reconcile denominators when adding fractions (M002), incorrectly inverting a fraction during multiplication (M003), and failing to invert the divisor during fraction division (M004). Consequently, the inverter and a zero-parameter label-prior baseline both achieve F1@5 of 0.889 and MRR of 1.000, while the inverter's misconception predictions vary very little across dialogues (SD approximately 0.002). The same pattern appears in the 81-dialogue non-overlapping sensitivity subset, indicating that overlap with the inverter training data does not explain this result.

The human-coded categories provide a broader interpretability check. The two coders achieve Cohen's $\kappa$ values of 0.701–0.847 and raw agreement of 86.5%–93.4% across the coded dimensions. Among cases on which the coders agree, the silver labels and inverter predictions match the broad KC category in 74.8% and 74.5% of applicable cases, respectively, and the binary misconception category in 93.4% and 92.4%. These results indicate reasonable agreement at a coarse category level, but they do not establish the validity of the finer 30-KC or 70-code representations.

Overall, RQ1 shows that the current labels are not consistently supported by dialogue-specific evidence beyond simple baselines and construction rules. The KC representation retains some structure, whereas the misconception representation is dominated by a repeated label pattern.

### *4.2 RQ2: Recoverability Across State Facets*

RQ2 examines how well the inverter can recover each component of the structured student-state record under the current label construction. The KC representation retains limited but detectable within-dialogue structure. Across 376 valid predictions, the mean Spearman correlation between predicted and silver KC rankings is 0.274 (SD=0.280, $p<.001$). Top-3 overlap is 40.7%, substantially above the 10% random expectation. The per-KC macro AUC is 0.505 [0.484, 0.525], however, indicating weak discrimination among dialogues within individual KCs. The higher pooled AUC of 0.617 [0.607, 0.629] should be interpreted cautiously because pooling across KCs also captures differences in KC prevalence rather than purely individualized prediction. KC ECE is 0.089, and mean entropy changes only from 0.630 with two dialogue turns to 0.638 with the full dialogue, providing little evidence that estimates become substantially more certain as additional dialogue is observed. The non-overlapping sensitivity subset shows the same general pattern. Across the 81 dialogues that do not overlap the inverter training or development folds, mean Spearman correlation remains positive at 0.248 and top-3 overlap remains high at 40.2%, whereas per-KC macro AUC remains weak at 0.478. The KC results therefore suggest limited but nonzero recoverability of relative within-dialogue KC structure, rather than reliable individualized mastery estimation. The other two facets provide substantially weaker evidence. For misconceptions, ranking performance can be reproduced by the label-prior baseline, indicating that high F1 and MRR do not reflect reliable recovery of dialogue-specific misconception information. For the four metacognition-labeled fields, Pearson correlation measures how well the inverter reproduces the deterministic Silver-Z targets. Because these targets were generated through construction rules rather than directly from observed metacognitive behavior, these correlations are interpreted only as reproduction of the label-construction procedure, not as evidence that the model has recovered student metacognition. RQ2 therefore produces a facet-specific conclusion: the KC targets preserve limited recoverable ordering within dialogues, whereas the current misconception codes and metacognition-labeled fields do not provide sufficient evidence for individualized interpretation.

## *4.3 RQ3: Forward replay and contextual shortcuts*

RQ3 examines whether the forward simulator makes meaningful use of the structured student state when predicting subsequent student responses. The primary analysis contains 9,987 full-context examples from 394 dialogues. After averaging NLL within each dialogue, supplying Silver-Z instead of Random-Z reduces NLL by 0.0036 at the one-turn horizon, 0.0025 at the three-turn horizon, and 0.0020 at the five-turn horizon. Compared with Pseudo-Z, the corresponding reductions are 0.0013, 0.0011, and 0.0007. Although these differences remain statistically significant after Holm correction, their absolute magnitudes are small. Thus, the post-processed structured state provides detectable but limited additional information when the simulator already receives the preceding dialogue.

The reduced-context analyses provide supplementary evidence. The state-only and context-dropout analyses each cover only three dialogues and are therefore treated as exploratory diagnostics. Silver-Z outperforms Random-Z in some state-only comparisons, but Pseudo-Z performs at least as well as Silver-Z. Context dropout similarly produces no consistent advantage for Silver-Z. These smaller analyses therefore do not change the conclusion from the substantially larger full-context evaluation. Results for RQ3 show that the structured state contributes only a small additional signal to next-response prediction under full dialogue context. Most of the predictive information appears to come from the preceding dialogue rather than from the supplied structured student-state record.

## *4.4 Progressive Diagnostic Analysis*

The progressive diagnostic analyses examine why misconception prediction appears strong under conventional ranking metrics despite providing little individualized information. First, E1 isolates the effect of label post-processing. Initial-Z contains 14 active misconception codes and exhibits dialogue-level variation, with entropy of 0.936 and an active-code-count SD of 0.65. Post-processing into Silver-Z, however, reduces this variation to the same four fraction-operation misconception codes, M001–M004, in every dialogue. Importantly, the problem is not introduced entirely by post-processing: even for the more variable Initial-Z labels, inverter F1@1 is 0.899 [0.884, 0.913], almost identical to the label-prior baseline of 0.901. High prediction performance therefore remains largely explainable by label prevalence.

The next analyses ask whether the dialogue itself contains misconception-related information. In E-I1, zero-shot `gpt-4o-mini` classification achieves macro-F1 of 0.184. In E-I2, a TF-IDF logistic-regression classifier reaches macro-F1 of 0.227 [0.216, 0.240], compared with a majority baseline of 0.074, with detectable information for categories such as arithmetic slips, quantity confusion, and relation misreading. These results indicate that the dialogue contains some misconception-relevant signal even though the current 70-code representation does not capture it effectively.

The remaining analyses identify a mismatch between the silver misconception schema and the broader human-coded categories. In E-I3, mapping the 70 silver codes to six human categories yields only 0.296 top-1 alignment accuracy and macro-F1 of 0.154. In E-I4, transferring the silver representation to the human-coded categories reduces macro-F1 further to 0.074, approximately the majority baseline. Finally, E2 finds no meaningful separation in ISS scores across Coder A's six misconception categories and again assigns the same four fraction-operation misconceptions, M001–M004, to 20 dialogues containing deliberately planted errors of different types. By contrast, a simple lexical probe identifies the planted-error category with 50% accuracy. Together, these analyses indicate that the misconception failure does not arise because tutoring dialogue contains no misconception-related information. Instead, two problems dominate: deterministic post-processing collapses Silver-Z toward the same four fraction-operation misconceptions across dialogues, and the 70-code silver schema aligns poorly with the misconception distinctions identified in the dialogue and by human coders. The resulting labels therefore have little practical value as individualized diagnoses, even when conventional ranking metrics appear strong.

## 5. Discussion and Conclusion

This study introduced Inverse Student Simulation (ISS) to examine whether structured student-state labels are supported by tutoring-dialogue evidence and subsequently used by a student simulator. The results are facet specific. KC mastery retains limited but detectable within-dialogue structure, with a mean Spearman correlation of 0.274 and 40.7% top-3 overlap, although per-KC discrimination remains weak and a simple rule-based baseline achieves lower Brier error. Misconception labels collapse toward the same four fraction-operation codes (M001–M004), allowing a label-prior baseline to reproduce strong ranking scores without individualized inference. The metacognition-labeled fields are deterministic functions of dialogue length and identifier hashing. Forward replay further shows that replacing the post-processed state with rule-based or random alternatives changes next-response prediction only slightly under full dialogue context, indicating that the simulator relies primarily on preceding dialogue information.

These findings highlight a key distinction between predicting a structured label and showing that it reflects student-specific information. High prediction scores can result from dominant labels, deterministic construction rules, or contextual shortcuts rather than individualized evidence. This is especially clear for misconceptions: although ranking metrics were strong, the same four codes appeared across all dialogues and could be reproduced without individualized inference. Yet the diagnostic analyses showed that the dialogues still contained some misconception-related information, suggesting that the problem lies partly in how that information is represented by the current label schema. ISS therefore supports evaluating label variation, grounding in dialogue evidence, performance against simple baselines, and facet-level recoverability.

The forward-replay results extend this concern to downstream simulation. Replacing Silver-Z with simpler or random alternatives produced only small changes in next-response prediction under full dialogue context, indicating that the simulator relied mainly on the preceding dialogue rather than the structured state. For applications such as teacher dashboards, problem selection, or personalized feedback, a state facet should therefore be supported by student-specific evidence and contribute meaningfully to downstream use. This favors facet-specific validation: KC representations with limited support may warrant refinement, whereas misconception or metacognition fields dominated by construction artifacts should be revised before being used to characterize individual students.

Several limitations define the scope of these findings. The 394-dialogue evaluation substantially overlaps the inverter training and development folds, although the central patterns remain in the 81-dialogue non-overlapping subset. Human annotations use broader categories than the 30 KC probabilities, 70 misconception codes, and four scalar fields, with Coder A as the primary diagnostic reference. MathDial also contains English mathematics dialogues with an LLM-simulated student role, and the experiments use one primary 3B-parameter inverter and specific label-construction rules. Future work should therefore evaluate fully held-out data, more closely aligned human annotations, alternative models and state-generation procedures, and additional educational contexts.

## References

Azevedo, R., Witherspoon, A. M., Chauncey, A., Burkett, C., & Fike, A. (2009, November). MetaTutor: A MetaCognitive Tool for Enhancing Self-Regulated Learning. In AAAI fall symposium: Cognitive and metacognitive educational systems (pp. 14-19).

Berthon, A., & van der Schaar, M. (2025). Language bottleneck models: A framework for interpretable knowledge tracing and beyond. arXiv preprint arXiv:2506.16982.

Corbett, A. T., & Anderson, J. R. (1994). Knowledge tracing: Modeling the acquisition of procedural knowledge. User modeling and user-adapted interaction, 4(4), 253-278.

Corbett, A. T., Koedinger, K. R., & Anderson, J. R. (1997). Intelligent tutoring systems. In Handbook of human-computer interaction (pp. 849-874). North-Holland.

Ghosh, A., Heffernan, N., & Lan, A. S. (2020, August). Context-aware attentive knowledge tracing. In Proceedings of the 26th ACM SIGKDD international conference on KDD (pp. 2330-2339).

Macina, J., Daheim, N., Chowdhury, S., Sinha, T., Kapur, M., Gurevych, I., & Sachan, M. (2023, December). Mathdial: A dialogue tutoring dataset with rich pedagogical properties grounded in math reasoning problems. In Findings of the ACL: EMNLP 2023 (pp. 5602-5621).

Mitton, J., Bhattacharyya, P., Smith, D., Christie, T., Abboud, R., & Woodhead, S. (2026). Misconception Diagnosis From Student-Tutor Dialogue: Generate, Retrieve, Rerank. arXiv preprint arXiv:2602.02414.

Piech, C., Bassen, J., Huang, J., Ganguli, S., Sahami, M., Guibas, L. J., & Sohl-Dickstein, J. (2015). Deep knowledge tracing. *Advances in neural information processing systems*, *28*.

Scarlatos, A., Baker, R. S., & Lan, A. (2025, March). Exploring knowledge tracing in tutor-student dialogues using llms. In Proceedings of the 15th LAK conference (pp. 249-259).

Stasaski, K., Kao, K., & Hearst, M. A. (2020, July). CIMA: A large open access dialogue dataset for tutoring. In Proceedings of the Fifteenth Workshop on Innovative Use of NLP for Building Educational Applications (pp. 52-64).

Suresh, A., Jacobs, J., Harty, C., Perkoff, M., Martin, J. H., & Sumner, T. (2022). The TalkMoves dataset: K-12 mathematics lesson transcripts annotated for teacher and student discursive moves. In *Proceedings of the Thirteenth Language Resources and Evaluation Conference* (pp. 4654–4662). European Language Resources Association.

Toomla, K., Weng, X., Kikas, E., Malleus-Kotšegarov, E., Aus, K., Azevedo, R., & Hooshyar, D. (2025). Measuring (meta)emotion, (meta)motivation, and (meta)cognition using digital trace data: A systematic review of K-12 self-regulated learning. In Proceedings of the 40th ACM/SIGAPP Symposium on Applied Computing (pp. 91–100). ACM. https://doi.org/10.1145/3672608.3707961

VanLehn, K. (2011). The relative effectiveness of human tutoring, intelligent tutoring systems, and other tutoring systems. Educational psychologist, 46(4), 197-221.

Wang, R., Zhang, Q., Robinson, C., Loeb, S., & Demszky, D. (2024, June). Bridging the novice-expert gap via models of decision-making: A case study on remediating math mistakes. In Proceedings of the 2024 Conference of the North American Chapter of the Association for Computational Linguistics: Human Language Technologies (Volume 1: Long Papers) (pp. 2174-2199).

Winne, P. H., & Perry, N. E. (2000). Measuring self-regulated learning. In Handbook of self-regulation (pp. 531-566). Academic Press.

Zhang, J., Shi, X., King, I., & Yeung, D. Y. (2017, April). Dynamic key-value memory networks for knowledge tracing. In Proceedings of the 26th WWW (pp. 765-774).

Zimmerman, B. J. (2000). Attaining self-regulation: A social cognitive perspective. In Handbook of self-regulation (pp. 13-39). Academic press.